\documentclass[twocolumn]{aastex631}

\usepackage{graphicx}	
\usepackage{amsmath}	
\usepackage{hyperref}
\usepackage{cprotect}

\usepackage{needspace}
\usepackage{etoolbox}
\pretocmd{\section}{\Needspace{4\baselineskip}}{}{}
\pretocmd{\subsection}{\Needspace{3\baselineskip}}{}{}
\pretocmd{\subsubsection}{\Needspace{3\baselineskip}}{}{}

\newcommand{\jr}{\color{black}}

\begin{document}

\title{Storms are Brewing in Orion: Survival of Exomoon Atmospheres Exposed to External Photoevaporation and Supernovae in the Orion Nebula Cluster}

\author[0000-0001-7615-6798]{James G. Rogers}
\affiliation{Institute of Astronomy, University of Cambridge, Madingley Road, Cambridge CB3 0HA, United Kingdom}

\author[0000-0002-9521-9798]{Mary Anne Limbach}
\affiliation{Department of Astronomy, University of Michigan, Ann Arbor, MI 48109, USA}

\author[0000-0001-7246-5438]{Andrew Vanderburg}
\affiliation{Center for Astrophysics, Harvard \& Smithsonian, 60 Garden Street, Cambridge, MA 02138, USA}

\author[0000-0002-4856-7837]{James E. Owen}
\affiliation{Astrophysics Group, Department of Physics, Imperial College London, Prince Consort Rd, London, SW7 2AZ, UK}

\author[0000-0001-9811-568X]{Adam L. Kraus}
\affiliation{Department of Astronomy, The University of Texas at Austin, Austin, TX 78712, USA}

\author[0000-0003-4288-0248]{Cathie J. Clarke}
\affiliation{Institute of Astronomy, University of Cambridge, Madingley Road, Cambridge CB3 0HA, United Kingdom}

\author[0000-0001-8943-9148]{Reza Ashtari}
\affiliation{Johns Hopkins APL, 11100 Johns Hopkins Rd, Laurel, MD 20723, USA}

\author[0000-0002-8399-472X]{Madyson G. Barber}
\altaffiliation{NSF Graduate Research Fellow}
\affiliation{Department of Physics and Astronomy, The University of North Carolina at Chapel Hill, Chapel Hill, NC 27599-3255, USA}

\author[0009-0002-2901-8661]{Kaylee Barrera}
\affiliation{Center for Astrophysics,  Harvard \& Smithsonian, 60 Garden Street, Cambridge, MA 02138, USA}

\author[0000-0002-9843-4354]{Jonathan J. Fortney}
\affiliation{Department of Astronomy and Astrophysics, University of California, Santa Cruz, Santa Cruz, CA 95064, USA}

\author[0009-0004-7835-3356]{Matson C. Garza}
\affiliation{Center for Astrophysics,  Harvard \& Smithsonian, 60 Garden Street, Cambridge, MA 02138, USA}

\author[0009-0008-5864-9415]{Brooke Kotten}
\altaffiliation{NSF Graduate Research Fellow}
\affiliation{Department of Astronomy, University of Michigan, Ann Arbor, MI 48109, USA}

\author[0000-0003-3654-1602]{Andrew W. Mann}
\affiliation{Department of Physics and Astronomy, The University of North Carolina at Chapel Hill, Chapel Hill, NC 27599, USA}

\author[0000-0003-2015-5029]{Allison M. McCarthy}
\affiliation{School of Physics, Trinity College Dublin, The University of Dublin, Dublin 2, Ireland}

\author[0000-0003-3980-7808]{Yao Tang}
\affiliation{Department of Astronomy and Astrophysics, University of California, Santa Cruz, Santa Cruz, CA 95064, USA}

\author[0000-0003-3008-1975]{Mikayla J. Wilson}\altaffiliation{NSF Graduate Research Fellow}
\affiliation{Department of Astronomy and Astrophysics, University of California, Santa Cruz, Santa Cruz, CA 95064, USA}



\begin{abstract}
Planets and moons that form in clustered star-forming environments are exposed to intense extreme ultra-violet (EUV) irradiation from nearby massive OB stars. We construct evolution models of exomoons orbiting young giant planets in the proximity to OB stars to investigate the stability of their primordial atmospheres. This is motivated by the recent \textit{JWST} identification of exomoon candidates orbiting STORM 58, a $\sim 8.5M_\text{jup}$ free-floating planetary-mass object in the Orion Nebula Cluster. This system lies at a projected separation of $\sim 3860$~AU to the massive binary $\theta^1$ Ori C. We find that moons with low masses ($\lesssim 1-2 M_\oplus$) on short orbital periods ($\lesssim 5$~days) are stripped of their atmospheres by bolometric heating from their young host planet itself, while intermediate-mass moons are stripped by external EUV photoevaporation. We note that the exact mass loss rates can be sensitive to the atmospheric opacities to incoming and outgoing radiation. In general, external photoevaporation can become important for atmosphere-hosting bodies within $\lesssim 10^4$~AU of massive OB stars. In the case of STORM 58, if $\theta^1$ Ori C1 ends its life in a successful supernova, thermal heating and ram-pressure stripping from the ejecta can drive vigorous but short-lived escape, with negligible impact on the total atmospheric mass budget. We speculate, however, that supernovae may dramatically alter atmospheric chemistry and weather on nearby atmosphere-hosting bodies.
\end{abstract}



\section{Introduction} \label{sec:intro}

The majority of stars, and hence planetary systems, do not form in isolation, but rather in clustered environments alongside tens to thousands of neighbouring stars \citep[e.g.][]{Lada2003,Krumholz2019}. A small number of massive OB stars dominate the radiative output of such regions, generating ultra-violet radiation fields that exceed those of the diffuse interstellar medium by many orders of magnitude \citep[e.g.][]{Fatuzzo2008,Winter2022}. Any gas reservoir in the vicinity of these stars is therefore subject to intense ionising irradiation during the earliest, and most formative, epochs of planet formation and evolution ($< 20$~Myr).

One of the most well-studied consequences of this irradiation is the external photoevaporation of protoplanetary discs. Far ultra-violet (FUV) and extreme ultra-violet (EUV) photons heat the weakly bound outer regions of a disc, launching thermal winds that truncate the disc and deplete its mass reservoir \citep[e.g.][]{Johnstone1998,Storzer1999,Adams2004,Clarke2007,Haworth2018}. The archetypal examples are the ``proplyds'' of the Orion Nebula Cluster (ONC), in which cometary ionisation fronts are observed to point towards the O6Vp-type binary $\theta^1$ Ori C \citep[e.g.][]{ODell1993,McCaughrean1996,Bally2000,Aru2024}. With an ionising photon output of $Q \sim 10^{49} \text{ photons s}^{-1}$ \citep[e.g.][]{Johnstone1998,Storzer1999}, $\theta^1$ Ori C drives mass loss rates of $\sim 10^{-7} - 10^{-6} \,M_\odot \text{ yr}^{-1}$ of nearby discs \citep{Ballering2023}. External photoevaporation is thus understood to shorten the timescale available for planet formation and to shape the resultant planet population \citep[e.g.][]{Scally2001,Whitworth2004,Facchini2016,Winter2018,Concha-Ramirez2019}.

Massive stars also influence nearby discs at the end of their lives: hydrodynamic simulations show that supernova ejecta impacting a protoplanetary disc drive ram-pressure stripping and truncation, albeit removing only $\lesssim 1\%$ of the disc mass for typical separations \citep[e.g.][]{Chevalier2000,Ouellette2007,Close2017,PortegiesZwart2018}. Such encounters are thought to efficiently inject short-lived radionuclides such as $^{26}$Al and $^{60}$Fe into discs, as invoked to explain the isotopic record of the early Solar System \citep[e.g.][]{Cameron1977I,Hester2005,Ouellette2010,Lichtenberg2016}.

Protoplanetary discs, however, are not the only gas reservoirs vulnerable to irradiation from massive OB stars. The primordial H/He-dominated atmospheres accreted by low-mass planets and moons are also weakly bound, and may likewise be stripped by EUV irradiation from nearby massive stars. This physics is well-studied in the context of close-in exoplanets, for which their host FGKM stars provide both the bolometric and ionising flux that drive atmospheric escape \citep[e.g.][]{Lammer2003,MurrayClay2009,Owen2013,Ginzburg2016,Gupta2019,Owen2024}. By contrast, the atmospheric evolution of low-mass bodies irradiated externally, by massive cluster members rather than a host star, remains largely unexplored. This scenario is particularly pertinent for free-floating planets and their satellites. In the lack of a host star, such objects receive negligible ionising flux from internal sources, meaning external irradiation from OB stars may be the dominant driver of atmospheric escape.

The GO $8155$ JWST/NIRCam time-domain survey of young ($0.5-3$~Myr) substellar objects in the ONC has yielded $\sim 40$ objects with masses $\lesssim 13 M_\text{jup}$ \citep{Limbach2026}. Of these, one particular planetary mass object, labelled as STORM 58 with a mass of $\sim 8.5 M_\text{jup}$, shows occultations from up to $3$ exomoon candidates. These have transit radii of $\sim 3-9R_\oplus$ and orbital periods of $\sim 1-5$~days, although both of these properties remain uncertain for all candidate objects \citep{Ashtari2026,Vanderburg2026}. The STORM 58 system sits at a projected distance of $\sim 3860$~AU ($0.019$~pc) from $\theta^1$ Ori C, meaning that external photoevaporation and supernovae explosion may play an important role in sculpting any moons' atmospheric evolution. In this paper, we use the STORM 58 system as a case study for the survival of primordial H/He-dominated atmospheres on low-mass bodies exposed to external EUV irradiation in young star-forming regions.

\section{Theory} \label{sec:method}

\begin{figure*}
    \centering
	\includegraphics[width=1.7\columnwidth]{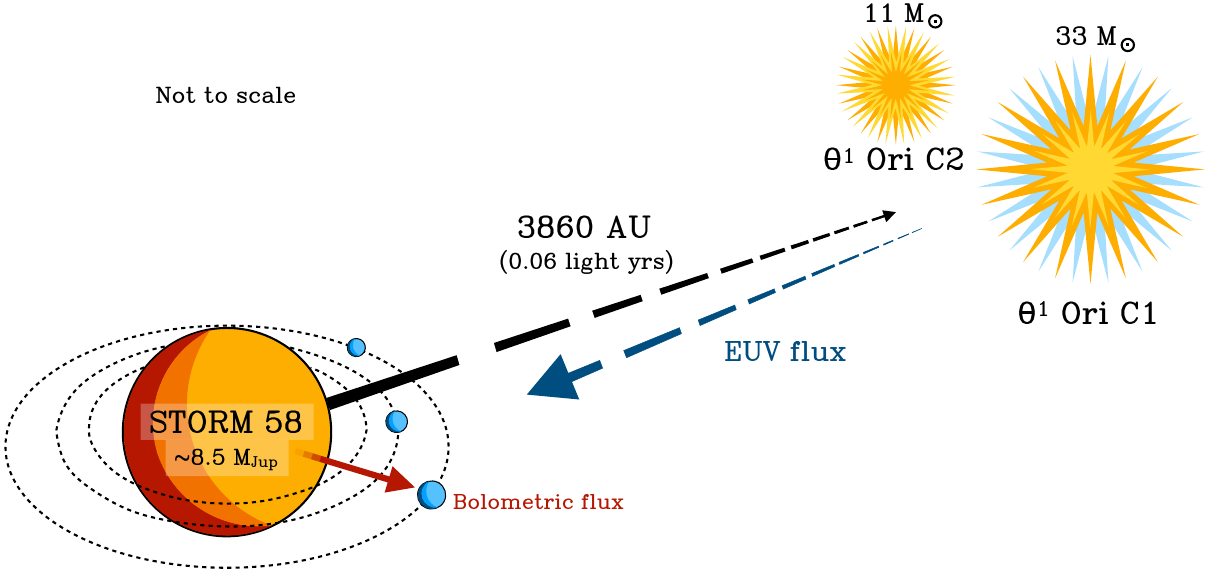}
    \cprotect\caption{A schematic for the physical setup of our modelled system within the Orion Nebular Cluster (ONC). All objects are assumed to be $0.5-3$~Myr old. We assume STORM 58 is a $8.5M_\text{jup}$ planet which irradiates its moons with bolometric flux. STORM 58 lies $3860$~AU away from $\theta^1$ Ori C, which comprises of 2 stars: C1 and C2 with masses of $33M_\odot$ and $11M_\odot$, respectively. These generate significant extreme ultra-violet (EUV) flux which also externally irradiate the STORM 58 system.} \label{fig:Schematic} 
\end{figure*}

To begin, we seek to understand the impact of various sources of irradiation that may affect the atmospheric evolution of low-mass bodies, such as planets and moons, in young star-forming regions. For now, we consider the longevity of primordial H/He-dominated atmospheres that were accreted during a planet/moon's formation in a protoplanetary/circumplanetary disc. As a case study, we focus on the exomoon candidates orbiting STORM 58 within the Orion Nebula Cluster (ONC). Our problem setup is shown as a schematic in Figure \ref{fig:Schematic}. We highlight that this analysis is also applicable to other low-mass objects in similar astrophysical environments. 

\subsection{Bolometric irradiation and escape driven by STORM 58} \label{sec:bolometric_heating}
STORM 58 is a $\sim 0.5-3$~Myr old $8.5\,M_\text{Jup}$ free-floating planet candidate. Due to its infancy, it is still hot from formation and radiates substantial bolometric luminosity, $L_\text{bol}$, that will irradiate any orbiting bodies. From \citet{Ashtari2026,Vanderburg2026},  STORM 58's current bolometric luminosity is $L_\text{bol} \sim 7 \times 10^{-4} \, L_\odot$, which sets the equilibrium temperature for an orbiting moon as:
\begin{equation} \label{eq:Teq}
    T_\text{eq} = \bigg ( \frac{L_\text{bol}}{16 \sigma \pi a^2} \bigg)^{\frac{1}{4}},
\end{equation}
where $a$ is the moon's semi-major axis, and $\sigma$ is the Stefan-Boltzmann constant. For a moon orbiting STORM 58, with a semi-major axis of $8 \times 10^{-3}$~AU, this results in an equilibrium temperature of $\sim 500$~K. Here we assume a circular orbit and zero Bond albedo. 

In the absence of any ionising radiation (which we will account for later), we assume a two-temperature radiative upper atmosphere, in-line with the studies from \citet{Guillot2010,Schulik2025}:
\begin{equation} \label{eq:T(r)}
    T(r) = \begin{cases}
         T_\text{low} = 2^{-\frac{1}{4}} T_\text{eq} & \text{for } r < R_\text{ph}\\
        T_\text{skin} = 2^{-\frac{1}{4}}T_\text{eq} (1+ \frac{\gamma_\kappa}{2} )^{\frac{1}{4}} & \text{for } r \geq R_\text{ph},
    \end{cases}
\end{equation}
where $r$ is the radial distance away from the moon and $R_\text{ph}$ is the photospheric radius, defined as the surface for which the optical depth to incoming bolometric irradiation is $\tau=2/3$. Here, $\gamma_\kappa \equiv \kappa_\text{in} / \kappa_\text{out}$ is the ratio of opacities to incoming and outgoing radiation. Large ratios ($\gamma_\kappa > 1$) imply the gas absorbs incident radiation more efficiently than it can cool, which creates temperature inversions in the upper atmospheres. In this study we assume a fiducial case in which these opacities are equal, e.g. $\gamma_\kappa=1$. We highlight that atmospheric escape rates can be exponentially sensitive to $\gamma_\kappa$ \citep{Schulik2025,Misener2024}, as shown in Section \ref{sec:BolvsPE}. The atmospheric composition controls these opacities, however, it is difficult to make any estimates without prior knowledge of such chemical abundances.

Below the photosphere, we assume the gas is isothermal at $T_\text{low}$ and in hydrostatic equilibrium within the effective potential of the moon and its host planet, $V_\text{eff}(r)$ (see Equation \ref{eq:V_eff}). The gas density profile as a function of radius, $\rho(r)$, is thus:
\begin{equation} \label{eq:density_profile_isotherm}
    \rho(r) = \rho_\text{rcb} \exp \bigg\{ \frac{V_\text{eff}(r) - V_\text{eff}(R_\text{rcb})}{c_\text{s,eq}^2} \bigg\},
\end{equation} 
where $M_\text{m}$ is the moon's mass and $c_\text{s,eq}$ is the gas sound speed set by the local temperature:
\begin{equation}
    c_\text{s,eq} = \sqrt{\frac{k_\text{B} T_\text{low}}{\mu}},
\end{equation}
where $\mu$ is the gas mean molecular weight, assumed to be $2.35$~amu for Solar metallicity gas, and $k_\text{B}$ is the Boltzmann constant. Above the photosphere, the gas is isothermal at $T_\text{skin}$, such that the density drops by a factor of $T_\text{low}/T_\text{skin}$ across the photosphere, before following Equation \ref{eq:density_profile_isotherm} with $c_\text{s,eq}$ replaced with $c_\text{s,skin}$ out to the escape radius, $R_\text{esc}$ \citep[e.g.][]{Schulik2025,Misener2026}. Below the radiative region sits a convective region, which we assume follows an adiabatic temperature profile. The radiative-convective boundary (RCB) has a radius and density denoted as $R_\text{rcb}$ and $\rho_\text{rcb}$ in Equation \ref{eq:density_profile_isotherm}. The density profile in the convective envelope is as follows:
\begin{equation} \label{eq:density_profile_adiabat}
    \rho(r) = \rho_\text{rcb}  \bigg[ 1 + \nabla_\text{ad} \frac{G M_\text{m}}{c_\text{s,eq}^2 R_\text{rcb}} \bigg( \frac{R_\text{rcb}}{r} - 1 \bigg) \bigg]^{\frac{1}{\gamma - 1}},
\end{equation}
where $\gamma_\text{ad}=5/3$ is the adiabatic index and $\nabla_\text{ad} \equiv (\gamma - 1) / \gamma$ is the adiabatic temperature gradient.  

The bolometric irradiation from STORM 58 can drive atmospheric escape from any orbiting moons, which we can model as an isothermal Parker wind \citep{Parker1958}. This follows the same physics as in the well-studied phenomena for highly irradiated exoplanets, including processes such as boil-off and core-powered mass loss \citep[e.g.][]{Owen2016,Ginzburg2016,Gupta2019,Owen2024,Rogers2024a,Tang2024,Misener2024,Misener2026}. Above the photosphere, the bolometrically-heated wind accelerates as it moves radially away from the moon, reaching supersonic velocities at the Bondi (sonic) radius, defined as:
\begin{equation}
    R_\text{B} = \frac{G M_\text{m}}{2 c_\text{s,skin}^2},
\end{equation}
where $c_\text{s,skin} = (k_\text{B} T_\text{skin} / \mu)^{1/2}$ is the sound speed set by the skin temperature from Equation \ref{eq:T(r)}. Material that is beyond the Bondi radius is unbound from the moon and causally disconnected from the subsonic wind beneath it. In our case, the tidal potential of the host planet also becomes important for the escaping atmosphere. For a tidally-modified isothermal wind \citep[e.g.][]{Erkaev2007,MurrayClay2009} the effective potential becomes:
\begin{equation}
    V_{\rm eff}(r) = -\frac{G M_{\rm m}}{r}
                        - \frac{G M_{\rm m}}{2}\frac{r^{2}}{R_{\rm Hill}^{3}}.
    \label{eq:V_eff}
\end{equation}
The escape radius, $R_\text{esc}$, is the sonic point of the tidally-modified wind, found by matching the effective potential, $\mathrm{d} V_\text{eff} / \mathrm{d}r$, with the thermal pressure gradient. We assert that any material beyond $R_\text{esc}$ is unbound from the moon. From this, we can calculate the bolometrically-driven mass loss rate as:
\begin{equation} \label{eq:Mdot_bol}
    \dot{M}_\text{bol} = 4 \pi R_\text{esc}^2 c_\text{s,skin} \,\rho(R_\text{esc}),
\end{equation}
where $\rho(R_\text{esc})$ is the gas density at the escape radius. For high densities, a Parker wind can exceed that allowed from energy conservation. Following \citet{Watson1981,Tang2024,Schulik2025}, we also introduce an energy-limited escape rate:
\begin{equation} \label{eq:Mdot_elim}
    \dot{M}_\text{e-lim} = \frac{\pi F_\text{bol}R_\text{ph}^3}{G M_\text{m}},
\end{equation}
where $F_\text{bol}=4\sigma T_\text{eq}^4$. The final bolometrically-driven mass loss rate is thus:
\begin{equation}
    \dot{M} = \min (\dot{M}_\text{bol}, \, \dot{M}_\text{e-lim}).
\end{equation}

\subsection{External photoevaporation from $\theta^1$ Ori C1}
Unlike a star or brown dwarf, giant planets are too cool and too low in mass to produce steady-state X-ray or extreme ultra-violet (EUV) output via coronal emission \citep[e.g.][]{Rodriguez-Barrera2015}. Under the assumption that STORM 58 does not orbit a host star itself, the main drivers of photoevaporative heating and escape are local massive stars in the ONC. Of particular note is $\theta^1$ Ori C, a binary system composed of C1, an O6Vp-type star with mass of $\sim 33M_\odot$, and C2, a B0V-type star with mass of $\sim 11 M_\odot$ \citep[e.g.][]{Kraus2009,Balega2014}. The projected distance between $\theta^1$ Ori C and STORM 58 is $\sim 3860$~AU \citep{Ashtari2026}, with an approximate upper limit on its true distance of $\sim 10^4$~AU, as discussed in Section \ref{sec:distance}.

$\theta^1$ Ori C generates $Q \sim 10^{49}$ ionising photons per second \citep[e.g.][]{Johnstone1998,Storzer1999}. At a distance of $d=3860$~AU, this yields an ionising flux of $\Phi \approx 2 \times10^{14} \text{ photons cm}^{-2} \text{ s}^{-1}$, which is comparable to the ionising irradiation received by a typical young, close-in exoplanet due to a pre-main sequence host star. We therefore expect both STORM 58 and any orbiting moons to experience analogous levels of photoevaporative mass loss. While this mass loss will have negligible effect on STORM 58 due to its high mass \citep[e.g.][]{MurrayClay2009}, orbiting satellites may be vulnerable to significant stripping of their primordial atmospheres. 

Three photon bands could in principle drive atmospheric escape; their differing absorption cross-sections determine which dominates. Extreme ultra-violet (EUV) photons ($h\nu \geq 13.6$~eV) penetrate and ionise  hydrogen up to column number densities of $\sim 10^{17} \text{ cm}^{-2}$. This creates a thin, well-defined ionisation front from which a hot $\sim 10^4$~K wind can be launched. X-rays, on the other hand, are higher energy and penetrate to larger column number densities of $\sim 10^{22} \text{ cm}^{-2}$. \citet{OwenJackson2012} showed that when the EUV flux is high, the X-ray-heated gas cannot accelerate to become supersonic before reaching the EUV ionisation front, hence X-rays do not drive the outflow. {\jr{Far-ultra-violet (FUV) photons cannot directly ionise hydrogen and only heat through H$_2$ pumping. In a dust-free case, H$_2$ pumping provides negligible heating, as the Lyman–Werner lines self-shield within column number densities $\sim10^{15}$ cm$^{-2}$ \citep{Draine1996,Rollig2006}. However, FUV photons can be absorbed by molecular photodissociation (e.g. H$_2$O, CH$_4$ and NH$_3$), which may exceed the bolometric heating and marginally increase mass loss rates. We discuss this in Section \ref{sec:BolvsPE}.}} With dust or polycyclic aromatic hydrocarbons (PAHs), FUV-driven photoelectric heating can also increase mass loss rates \citep[e.g.][]{Tielens1985ApJ,Gorti2004,Facchini2016,Haworth2023}. However, unlike protoplanetary gas discs, it remains unclear whether young planetary atmospheres would host significant dust or PAH components. As a result, and for the sake of simplicity, we only consider the dominant EUV heating channel in this study.

In order to link the external photoevaporative irradiation from $\theta^1$ Ori C with the bolometric heating from STORM 58 (Section \ref{sec:bolometric_heating}), we must determine the location of the ionisation front, $R_\text{IF}$, within the moon's atmosphere. If the ionisation front is exterior to the sonic point of the bolometrically-heated region, $R_\text{IF} > R_\text{esc}$, then the outflowing material is already unbound from the moon and photoevaporation has no impact on the mass loss rate. However, if the ionisation front pushes interior to the escape radius, $R_\text{IF} < R_\text{esc}$, then subsonic material is ionised, launching a hotter photoevaporative wind. Because recombination in the ionised region is fast, the gas is maintained in ionisation equilibrium and thermostats to $T_\text{i} \sim 10^{4}$~K. Here, heating from photoionisation balances against Ly$\alpha$ and recombination cooling, which thus fixes the temperature. We treat the ionised region as an isothermal wind with sound speed:
\begin{equation}
    c_\text{s,i} = \sqrt{\frac{k_\text{B} T_\text{i}}{\mu_\text{i}}},
\end{equation}
where at $T_\text{i}=10^{4}$~K and $\mu_\text{i} = 0.6$~amu. Following \citet{MurrayClay2009,Owen2024}, and assuming that every ionising photon crossing into the ionised column is consumed, either by balancing a recombination somewhere in the overlying gas or by ionising a neutral atom newly advected up through the front, one can show that:
\begin{equation} \label{eq:ioniation_front1}
    \frac{\Phi}{4} = \int_{R_\text{IF}}^\infty \alpha_\text{B} \, n_\text{i}(r)^2 \; \text{d}r + n_\text{IF} \, c_\text{s,i}.
\end{equation}
Here, $\alpha_\text{B}=2.6\times10^{-13} \text{ cm}^3 \text{ s}^{-1}$ is the case-B recombination coefficient and $n_\text{IF} = n_\text{i}(R_\text{IF})$ is the ionised hydrogen number density at the ionisation front. Here, the factor of $1/4$ accounts for the moon intercepting ionising photons over its cross section from a single direction, $\pi R_\text{IF}^2$, while the ionised gas escapes from the full spherical surface, $4\pi R_\text{IF}^2$. Whether the first or second term dominates in Equation \ref{eq:ioniation_front1} implies recombination-limited or photon-limited outflows, respectively \citep{OwenAlvarez2016}. In our case, we find the outflows are mostly photon-limited, meaning incident photons are depleted as they ionise advected neutral hydrogen rather than balancing recombinations.

At the ionisation front we enforce both mass and momentum conservation, assuming the front to be in steady state:
\begin{equation} \label{eq:jump}
\begin{split}
    \rho_{\rm n} u_{\rm n} & = \rho_{\rm i} u_{\rm i}, 
    \\
    \rho_{\rm n}\left(c_{\rm s,skin}^{2} + u_{\rm n}^{2}\right)
        & = \rho_{\rm i}\left(c_{\rm s,i}^{2} + u_{\rm i}^{2}\right),
\end{split}
\end{equation}

where subscripts ``n'' and ``i'' denote the neutral and ionised gas either side of the front. We assume that gas in the ionised region is rapidly accelerated to the ionised sound speed, such that $u_\text{i} \approx c_\text{s,i}$. Substituting this into Equation~\ref{eq:jump}, mass and momentum conservation fix the velocity at which neutral gas must approach the front:
\begin{equation} \label{eq:u_D}
u_\text{D} = c_\text{s,i} - \sqrt{c_\text{s,i}^2 - c_\text{s,skin}^2} \approx \frac{c_\text{s,skin}^2}{2 c_\text{s,i}},
\end{equation}
corresponding to a neutral Mach number $\mathcal{M}_\text{D} = u_\text{D}/c_\text{s,skin} \approx c_\text{s,skin}/2c_\text{s,i} \sim 0.05$. Such fronts are ``D-type'', in which neutral gas approaches the ionisation front at sub-sonic velocities (e.g. \citealt{Kahn1954, Spitzer1978}).

Beneath the front, the neutral gas follows an isothermal wind within the effective potential of Equation~\ref{eq:V_eff}. Its Mach number, $\mathcal{M}(r) = u_\text{n}/c_\text{s,skin}$, follows from Bernoulli's equation:
\begin{equation} \label{eq:bernoulli}
\frac{\mathcal{M}^2}{2} - \ln \mathcal{M} = 2 \ln r - \frac{V_\text{eff}(r)}{c_\text{s,skin}^2} + C,
\end{equation}
where the constant $C$ selects the solution. The transonic bolometric wind of Section~\ref{sec:bolometric_heating} corresponds to $\mathcal{M} = 1$ at $R_\text{esc}$. We define $r_\text{D}$ as the radius at which this transonic solution reaches $\mathcal{M}_\text{D}$. For $\mathcal{M}_\text{D} \sim 0.05$, this lies at $r_\text{D} \approx 0.3 - 0.6 \, R_\text{esc}$, with larger values when the tidal term in $V_\text{eff}$ is important.

Critically, an ionisation front can only regulate the outflow if it sits at or interior to $r_\text{D}$. In this case, the neutral gas beneath the front follows a sub-sonic breeze solution of Equation~\ref{eq:bernoulli}, with $C$ set by $\mathcal{M}(R_\text{IF}) = \mathcal{M}_\text{D}$, which connects to the density at the radiative-convective boundary through the profile of Section~\ref{sec:bolometric_heating}. Following \citet{Owen2024}, we solve for `this breeze solution simultaneously with Equations~\ref{eq:ioniation_front1} and \ref{eq:jump}, which yields the location of the ionisation front, $R_\text{IF}$, the ionised density at the front, $\rho_\text{i}(R_\text{IF})$, and the overall mass loss rate. If no such solution exists interior to $r_\text{D}$, the neutral gas reaches the front faster than $u_\text{D}$. The front then lies in the transonic part of the bolometric wind and has no impact on the mass loss rate. We can thus summarise the escape rates with the following:
\begin{equation} \label{eq:total_mlr}
\dot{M} = 
\begin{cases}
    \min (\dot{M}_\text{bol}, \, \dot{M}_\text{e-lim}) & \text{for } R_\text{IF} > r_\text{D}\\
    4 \pi R_\text{IF}^2 \, c_\text{s,i} \, \rho_\text{i}(R_\text{IF}) & \text{for } R_\text{IF} \leq r_\text{D}
\end{cases}
\end{equation}
where the first and second expressions represent bolometrically driven escape rates (Equations~\ref{eq:Mdot_bol} and \ref{eq:Mdot_elim}) and photoevaporative escape rates, respectively. At $R_\text{IF} = r_\text{D}$, the breeze solution is the transonic bolometric wind, meaning the mass loss rate varies smoothly between the two regimes. In our models, we find the outflows to be mostly photon-limited, with $\dot{M} \approx \pi R_\text{IF}^2 \Phi \mu m_\text{H}$, where $\mu = 1.33$ is the mass, in units of $m_\text{H}$, removed per ionisation for a Solar mixture of hydrogen and helium carried in the outflow.

We highlight that Equation~\ref{eq:total_mlr} is a limiting-regime prescription. \citet{Misener2026} find that the outflow can be quenched below both analytic rates close to this transition, meaning our escape rates in this regime should be considered upper limits. We do confirm that our photoevaporative escape rates remain below the EUV energy limit across our full parameter space, reaching at most $\sim 40\%$ of this limit for our most massive bodies ($\sim 5\,M_\oplus$). We note that in our adopted physical scenario we find the escape to be Roche-limited for the majority of scenarios considered in this study (e.g. meaning the Hill radius sits interior to the Bondi radius). This means escape rates may reduce as material likely outflows through L$1$ or L$2$ Lagrange points, whereas we have assumed it acts in a spherically symmetric manner \citep[e.g.][]{Erkaev2007,Jackson2017}. Furthermore, a modest orbital eccentricity may induce tidal heating comparable to the moon's own internal luminosity which would act to keep the atmospheres inflated and increase mass loss rates \citep[e.g.][]{Millholland2019}. We leave these complexities for future studies.

\subsection{Supernova-induced atmospheric escape}
The main sequence phase of OB stars are exceptionally short, with an expected lifetime of $\sim 5$~Myr and $\sim20$~Myr for $\theta^1$ Ori C1 and C2, respectively. Focussing on the more massive component, C1, it is well-established that a $33M_\odot$ star will eventually collapse to form a neutron star or black hole once the progenitor star evolves off of the main sequence. However, the exact evolutionary sequence to arrive at this outcome is difficult to predict. Massive stars $\gtrsim 25 M_\odot$ shed much of their hydrogen envelope through powerful stellar winds, potentially transitioning to Wolf-Rayet stars and subsequent Type Ib/c supernova \citep[e.g.][]{Crowther2007}. However, $\theta^1$ Ori C1 has been observed to host a magnetically confined wind, which may quench the overall hydrogen mass loss rate, leading to a Type IIP supernova \citep[e.g.][]{Donati2002,Wade2006,Petit2017}. Furthermore, it is not clear whether a successful supernova would even take place. Gravitationally-induced collapse of an electron-degenerate iron core initially launches an outwardly propagating hydrodynamic shock. The shock stalls due to the dissociation of heavy nuclei and neutrino losses from the post-shock region. Critically, the shock must be revived to drive a core-collapse supernova \citep[e.g.][]{bethe1985,OConnor2011,Sukhbold2016,Burrows2021,Burrows2024}. In light of these unknowns, we adopt two scenarios: a successful supernova and a failed supernova. In the former case, we assume a fiducial kinetic energy of $E_\text{SN} \sim 10^{51}$~erg for an ejecta mass of $M_\text{ej} \sim 15 M_\odot$. Low-mass bodies hosting atmospheres in the vicinity of such a supernova will experience atmospheric escape driven by both thermal heating and ram stripping due to ejected material. Here we provide details on these mechanisms and order-of-magnitude estimates of their impact.

\subsubsection{Supernova-induced thermally driven winds}
The initial shock breakout of a successful supernova releases $L_{\rm bo} \sim10^{45}\,{\rm erg\,s^{-1}}$ of light lasting $\sim10^3$~s \citep{Klein1978,Nakar2010}. For a hypothetical shock-breakout flash of $\theta^1$ Ori C1, the flux delivered to STORM 58 is $F_{\rm bo} \approx 2\times10^{10}\,{\rm erg\,cm^{-2}\,s^{-1}}$, which, if the atmosphere were in radiative equilibrium with it, would imply and equilibrium temperature of $T_{\rm eq} = (F_{\rm bo}/4\sigma)^{1/4} \approx 3100$~K. However, the equilibrium temperature is only meaningful once the atmosphere has reached radiative and hydrostatic balance with the incident flux. The neutral atmospheric structure, and hence the bolometric escape rate responds on the sound-crossing time, $t_{\rm sound}\sim R_{\rm esc}/c_\text{s,eq}\sim 5\times10^4$~s, which is sufficiently larger than the breakout duration to establish any equilibrium. With EUV/X-ray irradiation, flux is absorbed at column densities of $\Sigma \sim 10^{-5} - 10^{-2} \text{ g cm}^{-2}$, meaning the specific energy deposited, $\sim F_\text{bo} t_\text{bo}/\Sigma \sim 2\times10^{15}$ erg g$^{-1}$ for $t_\text{bo} \sim 10^{3}$~s, exceeds the local gravitational binding energy $GM_\text{m}/R_\text{esc}\sim6\times10^{11}\,{\rm erg\,g^{-1}}$. While this thin skin may become unbound, the total ablated mass is $\sim \pi R_\text{esc}^2\times 10^{-2} \, {\rm g\,cm^{-2}}\sim10^{18} \text{ g}$. $\sim 10^{-7}M_{\rm atm}$ for a $1M_\oplus$ moon with a $0.1\%$ atmospheric mass. We therefore treat the flash as a negligible heating source within the framework of our quasi-static modelling.

For a Type IIP event, hydrogen in the ejected material cools after the outbreak and recombines at $\sim 6000$~K. This produces a near constant bolometric luminosity plateau of $L_\text{pl} \sim 10^{42} \text{ erg s}^{-1}$~ for $\sim 100$~days \citep[e.g.][]{Popov1993,Kasen2009}. For the moons orbiting STORM 58, this provides an additional equilibrium temperature of $T_\text{eq, SN}\sim 580$~K, which is added to the value caused by the host planet, $T_\text{eq,tot}^4 = T_\text{eq}^4 + T_\text{eq,SN}^4$. For $\sim 100$~days, the supernova out-heats the moon's own planet, which will dramatically affect the upper atmosphere chemistry and weather patterns. This additional heating subsequently increases the bolometric mass loss rate due to an increased sound speed, $c_\text{s,eq}$ and inflated RCB radius, $R_\text{rcb}$. {\jr{Although this enhancement is large, the integrated mass loss remains negligible $\sim 10^{17} \text{ g} \sim 10^{-8} M_\text{atm}$ for a $0.1\%$ atmospheric mass.}} Following this plateau, the dominant heating arises due to radioactive decay in the ejected material, specifically $^{56}$Ni $\rightarrow$ $^{56}$Co $\rightarrow$ $^{56}$Fe. However, this quickly decays and provides negligible heating for the moons \citep[e.g.][]{Woosley1986}. Therefore, we ignore all thermal heating caused by the supernova after the plateau.

\subsubsection{Supernova-induced ram pressure stripping} \label{sec:ramstripping}

Supernova eject significant material into interstellar space. In order to understand ram-pressure stripping caused by this material passing by a moon, we require the density and velocity of the supernova ejecta at a separation $d$ as functions of time. Within days of the explosion (long before any material reaches STORM 58), the internal pressure of the ejecta becomes negligible compared with their kinetic energy and each mass element coasts ballistically, so the ejecta expand homologously with $r = v t$. The density of the ejecta is described by a broken power law in velocity, $v$ \citep{Chevalier1982, Matzner1999}. We assume a shallow inner profile $\rho \propto v^{-1}$ from the deep stellar envelope and a steep outer profile $\rho \propto v^{-10}$ from the shock-accelerated surface layers, joined at a transition velocity $v_t$. For more details, we refer the reader to Appendix \ref{app:ram}. Matching the total mass and kinetic energy fixes $v_t$ as:
\begin{equation}
v_t \simeq 1.20 \sqrt{\frac{2 E_{\mathrm{SN}}}{M_{\mathrm{ej}}}}
\simeq 3.1 \times 10^3~\mathrm{km\,s^{-1}}
\label{eq:vt}
\end{equation} 
where we assume our fiducial energy and ejected mass, $E_{\mathrm{SN}} = 10^{51}~\mathrm{erg}$, $M_{\mathrm{ej}} = 15~M_\odot$. At a separation $d$, the material passing the moon exerts a ram pressure $P_{\mathrm{ram}} = \rho v^2$ that peaks when the bulk material with velocity $v_t$ arrives at $t_{\mathrm{peak}} = d/v_t \approx 6.3~\mathrm{yr}$. This reaches a ram-pressure of $P_{\mathrm{ram}}^{\mathrm{peak}} \approx 1.5~\mathrm{erg\,cm^{-3}}$. Since STORM 58 lies deep within the low-density, wind-blown bubble formed by the progenitor during its main-sequence lifetime, we assume the ejecta are unshocked \citep{Weaver1977}. The opposite would be true if the swept up mass is comparable to the ejecta mass, however, the stellar wind mass swept up within $d$ ($\sim 10^{-5}~M_\odot$) is negligible against $15~M_\odot$ of ejecta.

The ejecta strip the atmosphere only to the depth where the ram pressure, $P_{\mathrm{ram}}$, balances the local pressure, which we label as $R_\text{strip}$. Since the maximum ram pressure is $\sim 9$ orders of magnitude below the pressure at the radiative-convective boundary, this strips only the outer atmosphere and never penetrates to the central mass reservoir. The exposed shell is removed on its sound-crossing time, capped by the rate at which the ejecta deliver momentum through the moon's cross-section. Integrated over the ram stripping event:
\begin{equation}
\Delta M \lesssim \frac{\pi R_{\mathrm{strip}}^2 \, \Sigma_{\mathrm{ej}} \, v_t}
{v_{\mathrm{esc}}} \sim 10^{-4}\,M_{\mathrm{atm}},
\label{eq:dM_ram}
\end{equation}
where the ejecta column is $\Sigma_{\mathrm{ej}} = M_{\mathrm{ej}}/4\pi d^2$ and assuming a $1M_\oplus$ moon with a $0.1\%$ mass atmosphere. This is consistent with hydrodynamic simulations of supernova ejecta stripping protoplanetary discs, which find $\lesssim 1\%$ mass loss \citep{Ouellette2007, Close2017}. A moon's atmosphere sits within a deeper gravitational well and is thus more stable to escape. Ram-pressure stripping is therefore also a negligible atmospheric escape mechanism.

Based on our order-of-magnitude estimates, we expect the atmospheric escape induced by a supernova to be negligible, meaning there is little difference between a successful or failed supernova for $\theta^1$ Ori C1 in terms of atmospheric mass budget. However, the intense irradiation from supernova will dramatically affect atmospheric chemistry and weather, which we discuss in Section \ref{sec:discussion}.

\section{Numerical Results} \label{sec:results}

\begin{figure*}
    \centering
	\includegraphics[width=2.1\columnwidth]{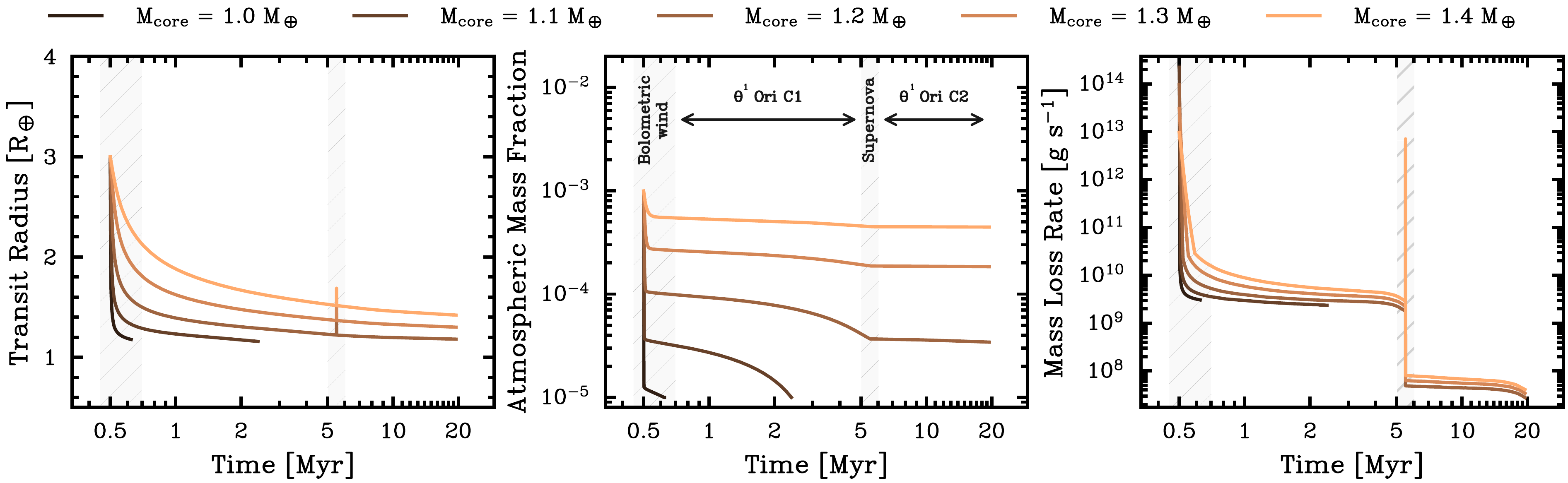}
    \cprotect\caption{Evolution of moons on a $5$ day orbital periods around STORM 58 with various core masses ranging from $1.0-1.4M_\oplus$. We assume an initial time (current age) of the moons to be $0.5$~Myr, with all initial transit radii set to $3R_\oplus$ and initial atmospheric mass fractions set to $M_\text{atm}/M_\text{core}=10^{-3}$. The transit radii, atmospheric mass fractions, and mass loss rates are shown in the left, central and right-hand panels, respectively. Lower mass moons begin with an escape phase driven by bolometric heating from STORM 58, then a phase driven by external EUV heating from $\theta^1$ Ori C1, followed by $\theta^1$ Ori C2. We assume $\theta^1$ Ori C1's main sequence phase ends at $5.5$~Myr, at which point it collapses forming a black hole. We include two scenarios: successful and failed supernovae, however, these are visually indistinguishable. We terminate the evolution at the end of $\theta^1$ Ori C2's main sequence phase at $19.5$~Myr.} \label{fig:ML_regimes} 
\end{figure*} 

Moving beyond order-of-magnitude estimates, we now explore the impact of external photoevaporation and supernova on the atmospheres of low-mass bodies with numerical models including all of the physics described in Section \ref{sec:method}. We use the semi-analytic thermal evolution model of \citet{Rogers2025b}, which derives from previous similar models exploring exoplanetary atmospheres \citep[e.g.][]{Ginzburg2016,Owen2017,Misener2021}. This involves solving two coupled ordinary differential equations for mass and energy conservation:
\begin{equation} \label{eq:dMdt}
    \frac{\mathrm{d} M_\mathrm{atm}}{\mathrm{d} t} = -\dot{M}, 
\end{equation}
\begin{equation} \label{eq:dEdt}
    \frac{\mathrm{d} E_\mathrm{m}}{\mathrm{d} t} = -L_\mathrm{rcb} + \frac{G M_\mathrm{m} \dot{M}}{R_\mathrm{rcb}},
\end{equation}
where the mass loss rate can be bolometric or EUV-driven, as given in Equation \ref{eq:total_mlr}. We account for additional mass loss caused by ram stripping during the supernova phase of  $\theta^1$ Ori C1, given by Equation \ref{eq:Mdot_ram_app}. Here, $E_\mathrm{m}$ is the total energy of the moon, with contributions from gravitational potential and thermal energy within the moon's core and atmosphere. We assume the moon has a core composition consistent with Earth's, using the mass radius relations of \citet{Fortney2007}. In Equation \ref{eq:dEdt} the first and second terms represent energy lost due to radiative diffusion and escaping gas, respectively \citep[e.g.][]{Tang2024}. The luminosity from the moon's radiative-convective boundary is found by matching convective and radiative-diffusion temperature gradients at this location:
\begin{equation} \label{eq:Lrcb}
    L_\text{rcb} = \frac{64 \pi \nabla_\text{ad} G M_\text{m}  \sigma T_\text{low}^4}{3 \, c_\text{s,eq}^2 \, \kappa_\text{rcb} \, \rho_\text{rcb}},
\end{equation}
where $\kappa_\text{rcb}$ is the Rosseland mean opacity for the gas at the radiative-convective boundary, for which we interpolate the Rosseland mean opacity tables from \citet{Kempton2023} for Solar-metallicity gas.

To account for the rapid changes in mass loss rate, particularly through supernova phases, we solve Equations \ref{eq:dMdt} and \ref{eq:dEdt} simultaneously with an adaptive step \verb|RK45| algorithm with a numerical tolerance of $10^{-9}$. At each timestep, we solve for the new radiative-convective boundary radius and density, given the new total atmospheric mass and energy. We then determine the transit radius following \citet{Guillot2010}. Each model's initial entropy is set via an initial transit radius. The transit radii for the moon candidates orbiting STORM 58 are in the range of $\approx 3-9 R_\oplus$, although we highlight significant uncertainty in this quantity as well as their orbital periods. \citep{Ashtari2026,Vanderburg2026}.

\subsection{Time dependence of the thermal irradiation}
\label{sec:Qt}
We account for the time-dependence of incident thermal irradiation with the use of stellar evolution models. For the bolometric irradiation from STORM 58, we use the \verb|sonora bobcat| sub-stellar, cloud-free models from \citet{Marley2021ApJ}. We interpolate these models for a mass of $8.5 M_\text{jup}$. Since we do not know the true age of the planet, we normalise the \verb|sonora| luminosity track to match the observed value of $L_\text{bol} \sim 7 \times 10^{-4} \, L_\odot$ at a chosen initial time, $t_\text{init}=0.5-3$~Myr \citep{Ashtari2026,Vanderburg2026}.

For $\theta^1$ Ori C1 and C2, we need only consider the ionising luminosity in their main-sequence phase, since their bolometric luminosities provide negligible heating to STORM 58. We construct an ionising photon rate, $Q(t)$, from the \verb|MIST| stellar-evolution tracks \citep{MIST-I2016,MIST-II2016} for a $33M_\odot$ and $11M_\odot$ star, taking the bolometric luminosity and effective temperature, $L_\text{bol}(t)$ and $T_\text{eff}(t)$, and weighting by the fraction of the blackbody photon flux above $13.6$~eV:
\begin{equation}
Q(t) \propto \frac{L_{\rm bol}(t)}{k_{\rm B}T_{\rm eff}(t)}
\int_{x_0(t)}^{\infty}\frac{x^2\,dx}{e^x - 1},\quad
x_0 = \frac{13.6\,{\rm eV}}{k_{\rm B}T_{\rm eff}},
\label{eq:Qt}
\end{equation}
where the integrand $x^2/(e^x-1)$ is the photon-number spectrum of a blackbody, and the lower limit $x_0$ is the ionisation threshold in units of $k_{\rm B}T_{\rm eff}$. We note that the ionising spectrum of an O star is not truly a blackbody due to line blanketing and self-absorption in the expanding stellar wind. Detailed atmospheric models yield ionising photon rates that can differ from the blackbody estimate by a factor of a few \citep[e.g.][]{Vacca1996, Martins2005}. Since we normalise $Q$ to the observed value of $\sim 10^{49}$~s$^{-1}$ at $t_{\rm init}$, this affects only the shape of $Q(t)$ through the main-sequence evolution rather than its absolute scale, and the blackbody weighting remains a reasonable approximation for our purposes. We find that C1 dominates the ionising output, contributing $\sim 98\%$ during its main sequence phase.

We assume that $\theta^1$ Ori C1 evolves off of the main sequence at $t=5.5$~Myr. Thus, by varying the initial time of the simulation, $t_\text{init}$, we can investigate the influence of the remaining main-sequence lifetime for C1. At $t=5.5$~Myr, we consider two scenarios; a successful and failed supernova. The simulation then continues, with external EUV irradiation being driven by $\theta^1$ Ori C2, before the end of its main sequence lifetime at $t=19.5$~Myr. We do not consider evolution beyond this point.

\subsection{Distance between STORM 58 and $\theta^1$ Ori C} \label{sec:distance}

Regarding the distance between STORM 58 and $\theta^1$ Ori C, our fiducial case of $d = 3860$~AU is strictly speaking a projected distance. The true separation can therefore be larger, which would act to reduce the incident ionising flux and thus mass loss rates induced by $\theta^1$ Ori C. The true distance is nevertheless bounded: the Trapezium cluster has dimensions of $\sim 0.05$~pc, or $\sim 10^4$~AU, so if STORM 58 belongs to this core then its true separation cannot exceed this value, which we show in Section~\ref{sec:discussion} to also be the regime in which external photoevaporation remains important. STORM 58 could in principle belong instead to the broader cluster distribution (half-mass radius $\sim 0.8$~pc; \citealt{Hillenbrand1998}) and be projected onto the core by chance, but the small solid angle involved makes this unlikely. The ONC has a velocity dispersion of $\sim 2$~km~s$^{-1}$ \citep[e.g.][]{Kim2019,Theissen2022}. Adopting this value, STORM 58 would cross its present separation in only $\sim 10^4$~yr, meaning it will experience extended quiescent periods at larger distances interspersed with close approaches to $\theta^1$ Ori C, or indeed with other massive members of the ONC. In light of these many unknowns, we adopt a constant separation for the remainder of this paper, but investigate how the results change this distance is varied in Section \ref{sec:STORM58_discussion}.

\subsection{Mass loss regimes}

In Figure \ref{fig:ML_regimes}, we show the evolution of our fiducial case; a moon at an orbital period of $5$~days around STORM 58, with an initial time of $t_\text{init}=0.5$~Myr. We vary the core mass from $1.0-1.4 M_\oplus$ with an initial transit radius of $3 R_\oplus$. We see that the moons with the lowest mass begin their evolution with a short-lived phase in which escape is driven by the bolometric irradiation from STORM 58. This results in high mass loss rates of $10^{11}-10^{14} \text{ g s}^{-1}$, which rapidly decrease as the planet contracts. This is the same heating mechanism as in a boil-off or core-powered mass loss phase for highly irradiated low-mass exoplanets \citep[e.g.][]{Ginzburg2016,Owen2016,Rogers2024a,Tang2024,Vanderburg2026}.

The rapid contraction of the atmosphere during the bolometric wind phase allows external EUV photons from $\theta^1$ Ori C to penetrate deeper into the planet and establish an ionisation front within the moon's upper atmosphere. Once these photons penetrate interior to the sonic point of the neutral bolometric wind, the outflow becomes EUV-driven. While the outflow is now heated to increased temperatures of $\sim 10^4$~K, the wind is launched at a lower density, hence the mass loss rates continue to reduce over time. Nevertheless, the EUV-driven photoevaporation phase is capable of stripping the lower-mass moons of their H/He-dominated atmosphere. Higher mass moons experience less bolometric escape since the higher surface gravity allows EUV photons to penetrate deeper within the bolometric sonic radius from the beginning of the evolution. 

At $5.5$~Myr, $\theta^1$ Ori C1 collapses into a neutron star or black hole and ceases to emit significant EUV irradiation. Figure \ref{fig:ML_regimes} includes evolution tracks with successful and failed supernova, although these cannot be visually distinguished. While the successful supernova case causes inflated transit radii (of order $\sim 10\%$) and high mass loss rates ($\dot{M}\sim10^{13} \text{ g s}^{-1}$), this has negligible impact on the moon's atmospheric mass budget due to the extremely short timescales of supernova. Following this phase, $\theta^1$ Ori C2 continues to induce EUV-driven photoevaporation, although the mass loss rates are significantly reduces due to its lower luminosity.

\begin{figure}
    \centering
	\includegraphics[width=1.0\columnwidth]{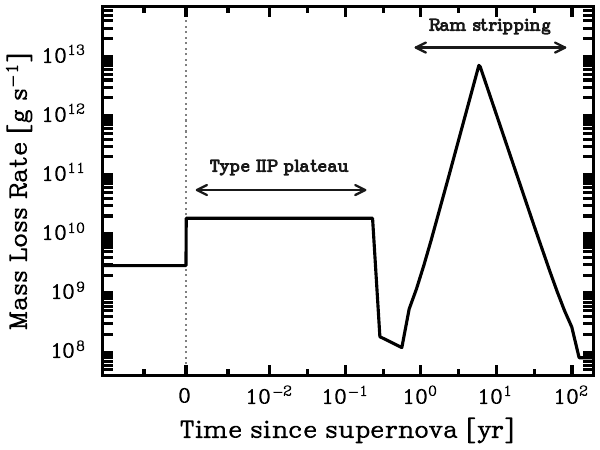}
    \cprotect\caption{The mass loss rate of a moon orbiting STORM 58 during a successful supernova phase of $\theta^1$ Ori C1. The moon has a core mass of $1.4M_\oplus$ with orbital period of $5$~days, initial transit radius of $3R_\oplus$, and initial atmospheric mass fraction of $10^{-3}$ at $0.5$~Myr. The supernova occurs at $5.5$~Myr. For a Type IIP supernova, the initial mass loss phase is caused by bolometric heating from the luminosity plateau. Once the ejecta reaches the moon, ram stripping also induces a secondary mass loss phase.} \label{fig:supernova_ML} 
\end{figure} 

Figure \ref{fig:supernova_ML} shows the mass loss rates of a moon with core mass of $1.4M_\oplus$ in the scenario of a successful Type-IIP supernova for $\theta^1$ Ori C1. At the onset of the supernova, which we assume occurs at $5.5$~Myr, the stellar ejecta recombine at $\sim 6000$~K and generate a near constant bolometric luminosity plateau lasting for $\sim 100$~days. This heating increases the moon's equilibrium temperature from $\sim 400-600$~K, inducing mass loss rates $\sim 10^{10} \text{g s}^{-1}$. At a distance of $3860$~AU, it takes $\sim 6$~years for the stellar ejecta to arrive at STORM 58. The ram-pressure stripping causes maximum mass loss rates of $\sim 10^{13} \text{ g s}^{-1}$, and lasts $\sim 10-100$~years. We find the ram stripping to be the dominant mass loss mechanism induced by the supernova.

\subsection{Atmospheric stability}

\begin{figure}
    \centering
    \includegraphics[width=1.0\columnwidth]{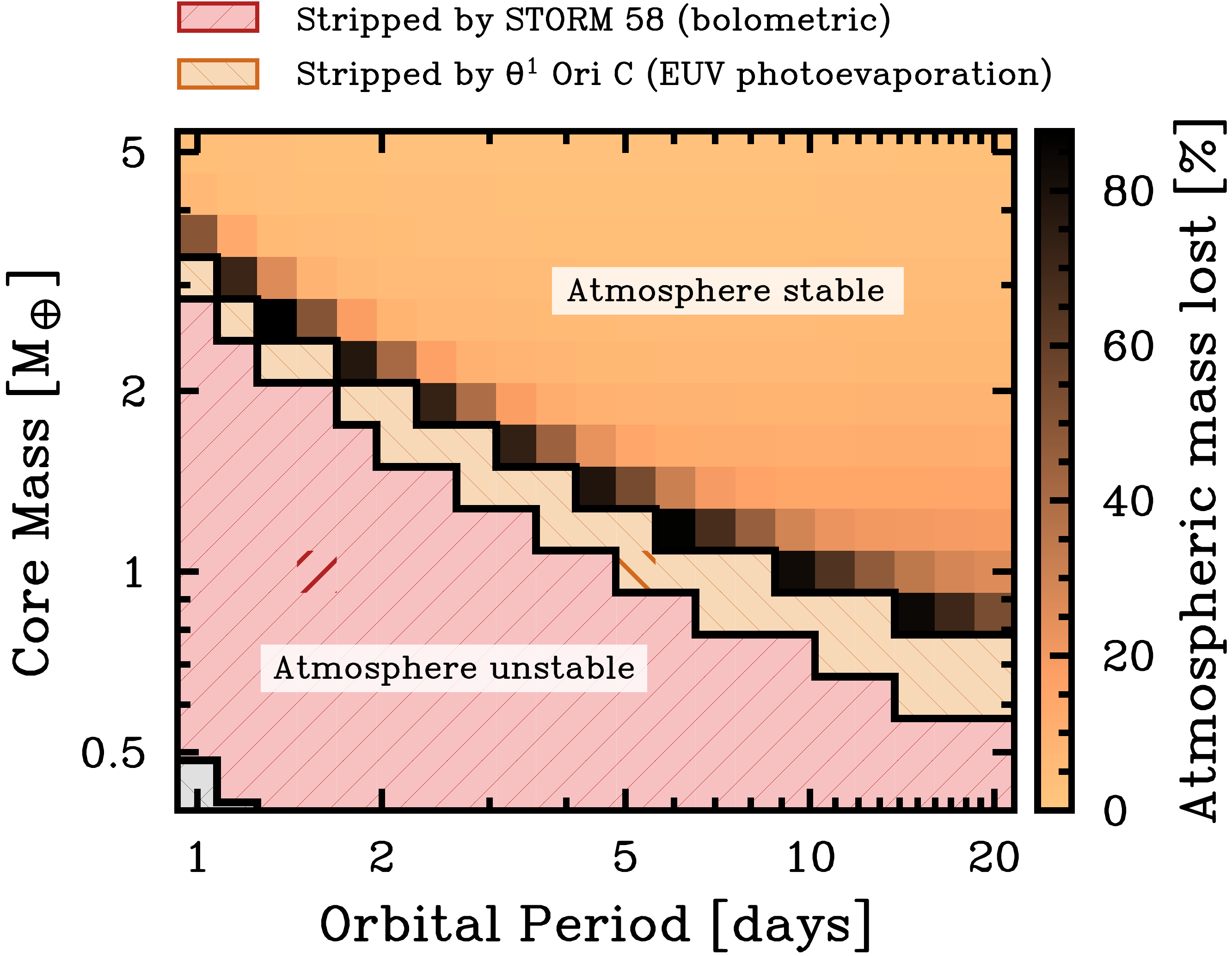}
    \cprotect\caption{Stability of H/He-dominated atmospheres for moons orbiting STORM 58. All moons begin with an initial transit radius of $3R_\oplus$ and atmospheric mass fraction of $10^{-3}$ at $0.5$~Myr. Atmospheres that are stripped in the bolometric regime, that is driven by STORM 58 itself, are marked with red etched regions. Moons that are stripped in the external EUV photoevaporation regime, driven by $\theta^1$ Ori C, are shown in orange etched regions. Moons that retain their atmosphere are colour coded based on the total mass fraction lost. Atmospheres that are not gravitationally bound are shown in grey.}
    \label{fig:Stability} 
\end{figure} 

Figure \ref{fig:Stability} shows the overall stability of atmospheres for moons orbiting STORM 58. All models begin at an initial transit radius of $3R_\oplus$ and atmospheric mass fraction of $10^{-3}$ at $0.5$~Myr. We define a moon to be stripped if it loses $>90\%$ of its atmospheric mass within $19.5$~Myr (the end of $\theta^1$ Ori C2's main-sequence lifetime). Lower-mass moons on shorter orbital periods experience higher equilibrium temperatures with shallower potential wells, meaning EUV photons do not penetrate beneath the bolometric sonic surface. As a result, bolometric heating from STORM 58 itself is capable of stripping moons in this region of parameter space, as highlighted with a red-etched region. Intermediate and high-mass moons allow for EUV photons to establish an ionisation front interior to the bolometric sonic radius, meaning their mass loss history is dominated by EUV photoevaporation caused by $\theta^1$ Ori C. Moons with intermediate masses can be stripped in this regime, as highlighted with a orange-etched region. Moons that retain an atmosphere are shown in the upper-right region of Figure \ref{fig:Stability}, coloured based on the fraction of atmospheric mass stripped. For low-mass, short orbital periods, the initial atmosphere is unbound from the atmosphere (e.g. the Bondi or Hill radii are interior to the moon's core radius). We represent this region of parameter space as a grey area. 

\begin{figure*}
    \centering
	\includegraphics[width=2.1\columnwidth]{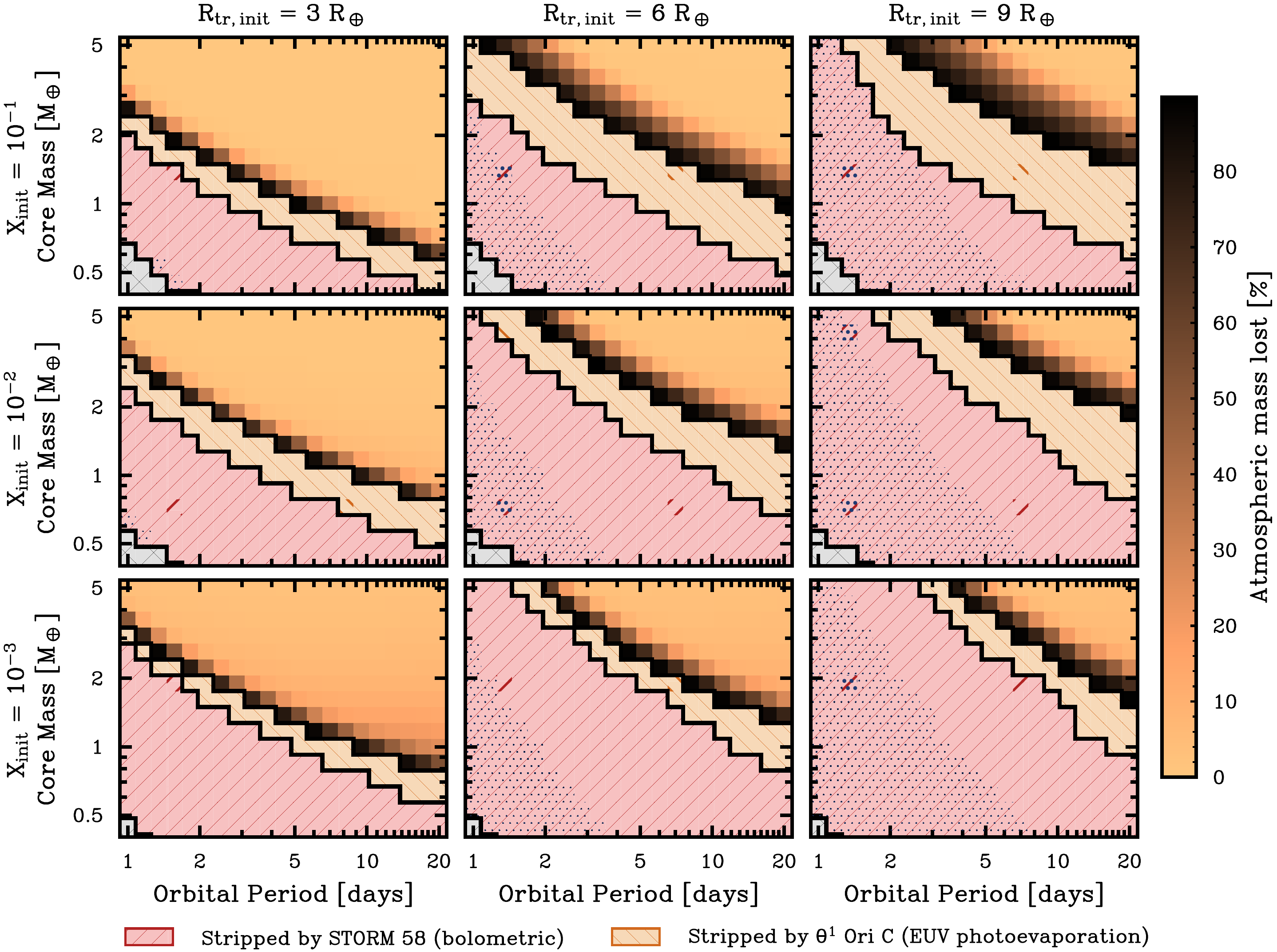}
    \cprotect\caption{Extended stability analysis for moons orbiting STORM 58. All moons begin evolution at $0.5$~Myr. Colours match that of Figure \ref{fig:Stability}. Dotted regions represent initial conditions in which the transit radius would exist above the escape radius.} \label{fig:Stability_grids} 
\end{figure*}

In Figure \ref{fig:Stability_grids}, we extend the aforementioned stability analysis to a larger parameter study. We show the regions of atmospheric stability for moons with initial transit radii of $3R_\oplus$, $6R_\oplus$ and $9R_\oplus$ in the left, central, and right-hand panels, respectively. We also vary the initial atmospheric mass fraction with values of $10^{-3}$, $10^{-2}$ and $10^{-1}$ in the bottom, middle and top rows, respectively. For all models, we assume an initial start time of $0.5$~Myr. Increasing this time simply reduces the integrated flux received by the moons, meaning fewer moons are stripped. This simply shifts the boundaries in Figures \ref{fig:Stability} and \ref{fig:Stability_grids} in the direction of lower core masses and shorter orbital periods. 

Intuitively, we find that more moons are stripped if they begin with lower atmospheric mass fractions, or if they begin with a larger transit radii and thus larger cross-sections to irradiation. In some cases, we find that the enforced initial transit radius would {{require a filled Roche lobe}}, which we show as a dotted region. Such an atmosphere would be undergoing rapid mass loss and radial contraction, akin to a boil-off phase, and so the probability of observing such a system during its earliest evolutionary phase would be vanishingly small. We find that higher mass moons may never experience a bolometric escape phase if an ionisation front initially exists below the bolometric sonic radius. For the moons that do experience an initial bolometric escape phase and their atmosphere survives, the mass loss is driven by EUV photoevaporation for the remainder of its evolution, regardless of a moon's mass or equilibrium temperature. 

\section{Discussion} \label{sec:discussion}

We have investigated the longevity of low-mass H/He-dominated atmospheres in the vicinity of massive OB stars driving EUV photoevaporation. As a case study, we have focussed on the exomoon candidates orbiting STORM 58 in the Orion Nebular Cluster (ONC). This system sits at a projected distance of $3860$~AU from $\theta^1$ Ori C. Weakly gravitationally bound atmospheres are thus analogous to the gas in evaporating protoplanetary discs in the ONC, commonly referred to as ``proplyds''.

\subsection{Bolometric vs. photoevaporative mass loss} \label{sec:BolvsPE}
In this study we have modelled the interplay between bolometric and photoevaporative-induced atmospheric escape. In our case, these two heating functions arise from different sources: moons are heated bolometrically by their young host planet, while distant OB stars provide ionising flux capable of inducing photoevaporation (see Figure \ref{fig:Schematic}). Which of these heating sources drives escape depends on how deep the EUV photons can penetrate within a moon's atmosphere. Critically, ionising photons must penetrate interior to the sonic point of the bolometrically-driven wind in order to dictate the escape rate. This is the exact same physics as applied to highly irradiated exoplanets orbiting FGK stars, for which the host star provides both bolometric and ionising flux \citep[e.g.][]{Owen2024,Rogers2024a,Misener2026}. Like in these aforementioned studies, we find that higher mass moons with lower equilibrium temperatures (longer orbital periods) spend more of their lifetime undergoing photoevaporative mass loss. 

\begin{figure}
    \centering
	\includegraphics[width=1.0\columnwidth]{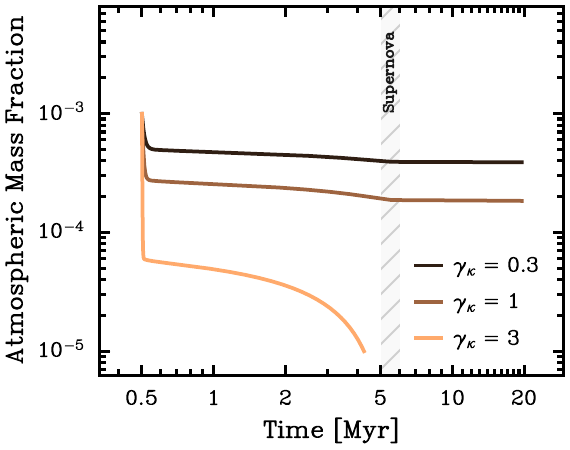}
    \cprotect\caption{The atmospheric mass fraction evolution of STORM 58 moons for various opacity ratios to incoming and outgoing bolometric radiation, $\gamma_\kappa = \kappa_\text{in}/\kappa_\text{out}$. This is shown for a $1.3M_\oplus$ core on a {\jr{$5$~day}} orbital period with initial atmospheric mass fraction of $10^{-3}$ and initial transit radius of $3 R_\oplus$.} \label{fig:gamma} 
\end{figure} 

One of our simplifying assumptions when considering bolometric atmospheric escape has been to assume equal mean opacities to incoming and outgoing irradiation, e.g. $\gamma_\kappa = 1$ in Equation \ref{eq:T(r)}. \citet{Schulik2025} showed that the bolometric escape rates of low-mass moons are exponentially sensitive to this opacity ratio, with larger values of $\gamma_\kappa$ increasing the skin temperature and thus mass loss rates \citep[see also][for its application to exoplanets]{Misener2024}. We confirm this in Figure \ref{fig:gamma}, in which we show the atmospheric mass fraction evolution for a $1.3M_\oplus$ moon on a $3$~day orbital period with initial atmospheric mass fraction of $10^{-3}$ and initial transit radius of $3R_\oplus$. Increasing the opacity ratio by a factor of $10$ can increase the mass loss rates such that the atmosphere is $\sim 10\times$ less massive by the end of the bolometric escape phase. {\jr{Equivalently, increasing the opacity ratio by a factor of $10$ increases the transition from stripped to retained atmosphere in Figure \ref{fig:Stability} from $\sim2.0 M_\oplus$ to $\sim2.8 M_\oplus$ at an orbital period of $2$~days.}} The chemical composition of the atmosphere determines the opacities, however, in the absence of any constraints, little is known of their true values. \citet{Schulik2025} explored various atmospheric compositions, including CH$_4$, H$_2$O and NH$_3$ opacity sources at different equilibrium temperatures, and showed that this can vary the bolometric escape rates by $\sim3$ orders of magnitude before hitting the energy limit. {\jr{Furthermore, FUV flux from $\theta^1$ Ori C \citep[$G_0 \approx 5\times10^{6}$, e.g.][]{Storzer1999} can be absorbed by molecular photodissociation of H$_2$O, CH$_4$ and NH$_3$ within surface densities of $\sim2\times10^{-4}$ g cm$^{-2}$ of the ionisation front. Balancing the absorbed FUV flux against cooling at the \citet{Freedman2014} Solar metallicity Planck-mean opacity, $T^4 = T_\text{skin}^4 + \kappa_\text{FUV} F_\text{FUV}/(4\sigma\kappa_\text{P})$, gives a layer $1.3$–$1.6$ times hotter than $T_\text{skin}$, equivalent to an effective $\gamma_\kappa \approx 7$ – $17$ within that layer. However, the layer spans only the top few scale heights of the bolometric wind's launch region, and during the strongest bolometric escape it lies above the sonic point. We estimate that this could increase the bolometric mass loss rate of moons near the boundary between the bolometric and photoevaporative regimes by up to a factor of $\sim2$. Testing this would require a full radiative-transfer hydrodynamic model and is beyond the scope of this work.}} Nevertheless, EUV photoevaporation will eventually dominate the mass loss for atmospheres that survive the bolometric regime. EUV photoevaporation is not dependent on $\gamma_\kappa$, meaning its associated uncertainty is less important.

In this study we have only focussed on the evolution of primordial Solar-metallicity H/He-dominated atmospheres, presumably accreted from protoplanetary or circumplanetary discs. However, several processes can increase the mean molecular weight of such atmospheres. Chemical interactions with a young molten magma surface can introduce heavy chemical species into the atmosphere \citep[e.g][]{Chachan2018,Kite2021,Schlichting2022,Misener2023,Rogers2025c}. Furthermore, atmospheric escape can cause mass fractionation, in which heavier elements remain bound to a planet as lighter elements escape \citep[e.g.][]{Zahnle1986,Hunten1987,Chassefiere1996,Luger2015,Cherubim2024}.  This change in atmospheric chemistry changes the opacities and thus escape rates, as previously discussed \citep{Schulik2025}. We leave this additional complexity for future work.

\subsection{The impact of supernova}

\begin{figure}
    \centering
	\includegraphics[width=1.0\columnwidth]{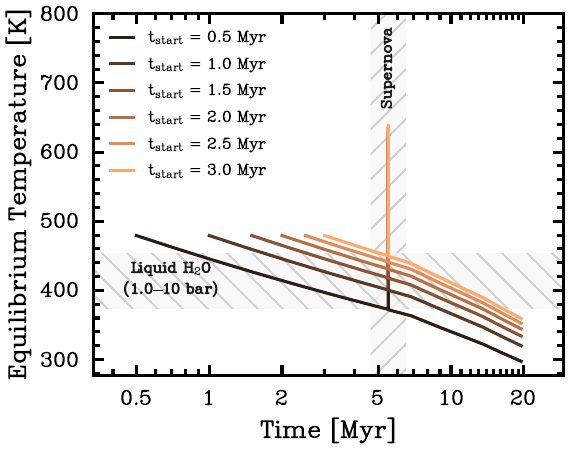}
    \cprotect\caption{The evolution of equilibrium temperature for moons orbiting STORM 58 with an orbital period of $3$~days. This is shown for a range of initial times from $t_\text{start}=0.5-3$~Myr. The equilibrium temperature temporarily reaches values $\gtrsim 600$~K during the supernova phase of $\theta^1$ Ori C1 at $5.5$~Myr. H$_2$O may condense out of a thin, high mean molecular weight atmosphere between temperatures of $\sim 373-450$~K for pressures of $1-10$~bar.} \label{fig:Equilibrium_temperature} 
\end{figure} 

Our models have shown that the relatively short timescales of supernova mean that they have little impact on the total mass budget of even small atmospheres. However, this does not mean that they do not affect the atmospheric conditions during this phase.

In Figure \ref{fig:Equilibrium_temperature}, we show the equilibrium temperature of moons orbiting STORM 58 on an orbital period of $3$~days. This is shown for various initial start times of $0.5-3$~Myr. As the host planet cools after its formation, the equilibrium temperature of the orbiting moons decreases. If we assume $\theta^1$ Ori C1 undergoes a core-collapse Type IIP supernova at $5.5$~Myr, then the equilibrium temperature temporarily increases from $\sim400$~K to $\sim600$~K. This lasts for $\sim 100$~days, this being the length of a typical Type IIP supernova luminosity plateau (see Figure \ref{fig:supernova_ML}). Before this event, it is interesting to note that the equilibrium temperature falls into the regime in which H$_2$O may condense out of a thin, high mean molecular weight atmosphere. In Figure \ref{fig:Equilibrium_temperature}, we show this for a range of atmospheric pressures between $1-10$~bar using the Clausius–Clapeyron relation. 

In Figures \ref{fig:Stability} and \ref{fig:Stability_grids}, we have shown that higher mass moons can retain a H/He-dominated atmosphere. However, smaller mass moons can be stripped of their primordial atmospheres before the supernova phase of $\theta^1$ Ori C1. As a result, they do not retain an optically thick atmosphere capable of shielding a liquid water ocean from the supernova flux. Considering a moon with an optically thin, high mean molecular weight atmosphere atop a liquid water ocean, we can estimate the impact of the supernova irradiation. During a Type-IIP plateau, a bolometric luminosity of $L_\text{pl} \sim 10^{42} \text{ erg s}^{-1}$ provides an average flux of $\sigma T_\text{eq}^4 \approx 7.3 \times 10^6 \text{ erg cm}^{-2} \text{ s}^{-1}$, providing an equilibrium temperature of $600$~K. This represents an increased irradiation by a factor of $\sim 5-10$ compared to its pre-supernova equilibrium temperature $\sim 400$~K (see Figure \ref{fig:Equilibrium_temperature}). Evaporating steam will setup a runaway greenhouse effect, saturating the outgoing long-wave flux at $\sim 3\times10^5 \text{ erg cm}^{-2} \text{ s}^{-1}$ \citep[][]{Goldblatt2013,Kopparapu2013}. The incident flux exceeds this value by a factor of $\sim 20$, meaning that the net flux available to heat a liquid water ocean is $\sim 7 \times 10^6 \text{ erg cm}^{-2} \text{ s}^{-1}$. Integrated over $100$~days gives a total absorbed flux of $\sim 6 \times 10^{13} \text{ erg cm}^{-2}$. {\jr{This energy goes into raising water from $400$~K to its boiling point. Over the $1-10$ bar range in Figure \ref{fig:Equilibrium_temperature}, the boiling point lies at $\sim 370 - 450$~K, requiring a specific energy of $c_\text{p} \Delta T \lesssim 2 \times 10^{9} \text{ erg g}^{-1}$ for a specific heat capacity of $2 \times 10^{7} \text{ erg g}^{-1} \text{ K}^{-1}$.}} More energy is then required to supply the latent heat of vaporisation, $L_\text{v} = 2.3 \times 10^{10} \text{ erg g}^{-1}$. As an approximate order of magnitude estimate, we can assume a mixed ocean layer depth of $h_\text{mix}$ that must be heated to its boiling point, meaning the total energy required is:
\begin{equation}
    E = \rho \, h_\text{mix} \, c_\text{p} \,\Delta T + \rho \,d_\text{evap}L_\text{v},
\end{equation}
where $\rho = 1 \text{ g cm}^{-3}$ and $d_\text{evap}$ is the ocean depth that is then evaporated. For a conservative mixing depth of $h_\text{mix} \sim 20-50$~m and assuming a sufficiently short Earth-like mixing timescale of $\sim$~hours, this yields evaporated ocean layers of $\sim 15-30$~m. For an Earth-sized moon, this would increase the mass of the atmosphere by a factor of $\sim 2-3$, significantly altering weather systems and atmospheric chemistry. Note that the supernova shock breakout supplies a much higher flux $\sim 2.4 \times 10^{10} \text{ erg cm}^{-2} \text{ s}^{-1}$ , but only for $\sim 1000$~s. This is mostly received as EUV/X-ray photons, which would be absorbed in the upper atmosphere at column densities of $\sim 10^{-5}-10^{-2} \text{ g cm}^{-2}$. While this thin layer would become unbound, the shock-breakout flash would have little effect on an underlying liquid water ocean.

\subsection{The STORM 58 system} \label{sec:STORM58_discussion}

\begin{figure}
    \centering
	\includegraphics[width=\columnwidth]{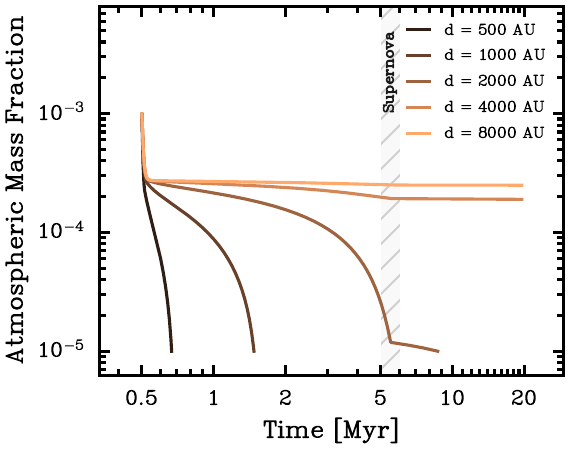}
    \cprotect\caption{The atmospheric mass fraction evolution of STORM 58 moons at various assumed distances from $\theta^1$ Ori C. This is shown for a $1.3M_\oplus$ core on a {\jr{$5$~day}} orbital period with initial atmospheric mass fraction of $10^{-3}$ and initial transit radius of $3 R_\oplus$.} \label{fig:separation} 
\end{figure}
We have focussed on the STORM 58 system as a case study for external photoevaporation of atmosphere-hosting bodies in young star forming regions. Since the ONC is our nearest ``typical'' star forming region and a candidate system has now been identified, it tentatively suggests that such astrophysical systems may be common in general. {\jr{Our analysis suggests that if moons do exist in the STORM 58 system, they require core masses $\gtrsim 2-3 M_\oplus$ in order to be observed with transit radii of $3-9R_\oplus$ \citep{Vanderburg2026}. Less massive moons would be stripped and contract too rapidly to be observed in such an inflated state (see Figure \ref{fig:ML_regimes}), unless they are serendipitously observed during their fleeting boil-off phase on timescales $\sim 10^5$~yr.}} We now discuss several unknowns regarding the STORM 58 system, not to mention its unconfirmed observational status at the time of writing, which requires photometric follow-up. 

Firstly, the true distance between STORM 58 and $\theta^1$ Ori C is unknown. In this study we have assumed the projected distance of $d=3860$~AU is the true distance, however, STORM 58 is likely a foreground or background object relative to $\theta^1$ Ori C. Furthermore, we currently have no information regarding proper motion of STORM 58. The stellar velocity dispersion in the ONC is $\sim 2 \text{ km s}^{-1}$ meaning that the distance between STORM 58 and $\theta^1$ Ori C will likely change dramatically over the next $20$~Myr \citep[e.g.][]{Kim2019,Theissen2022}. In Figure \ref{fig:separation}, we show the atmospheric mass evolution for a {\jr{$1.3M_\oplus$}} core on an orbital period of $5$~days with an initial transit radius of $3R_\oplus$ and initial atmospheric mass fraction of $\sim10^{-3}$ for various assumed distances between STORM 58 and $\theta^1$ Ori C. In this case, external photoevaporation plays an important role for distances $\lesssim 8000$~AU. In general, when considering evolution across a range of masses and orbital periods, we find that external photoevaporation is important for distances within $\lesssim 10^4$~AU, or equivalently a time-integrated EUV flux of $\gtrsim 10^{28}$~photons cm$^{-2}$. Atmospheric escape rates scale as $1/d^2$ and so mass loss is dominated by the time spent at closest approach. {\jr{Since our models assume a fixed distance, they represent upper limits for externally driven EUV atmospheric loss.}}

The orbital orientation of any moons will also affect their mass loss. If the orbital plane of STORM 58 is perpendicular to the separation vector towards $\theta^1$ Ori C, then only a single hemisphere of the moons will be exposed to EUV irradiation. However, if the orbital plane is parallel, the EUV exposure will cover the entire rotation phase of each moon. There is also the possibility that a moon may pass through the shadow of the planet, periodically protecting it from EUV irradiation. Since the moons are young, it is unclear whether they will have established a permanent day-side to STORM 58 through tidal-locking. 

One of the important unknowns is the age of STORM 58, which determines its cooling evolution and thus bolometric heating of any orbiting moons. In addition, the true age of $\theta^1$ Ori C is also not known, which determines the remaining time of their main-sequence evolution. A reduced lifetime reduces the integrating EUV flux received at STORM 58. The stellar wind mass loss rates will also determine their supernova type, if a core-collapse supernova is indeed successful \citep[e.g.][]{Petit2017,Burrows2024}. $\theta^1$ Ori C1 and C2 form a close binary system on an eccentric orbit of $e\approx0.6$ with a periastron of $\lesssim 2$~AU \citep{Kraus2009}. If C1 undergoes a successful supernova, then depending on the particular orbital phase, C2 may be ejected from the system due to a gravitational kick \citep[e.g][]{Blaauw1961,Brandt1995,Burrows2024,Janka2024}.

\section{Conclusions} \label{sec:conclusion}
We have investigated the impact of external irradiation from massive OB stars on the atmospheres of nearby planets and moons in star-forming regions. As a case study, we have focussed on the planetary mass STORM 58 system in the Orion Nebula Cluster (ONC), which hosts up to $3$ candidate moons \citep{Limbach2026,Ashtari2026,Vanderburg2026}. Our conclusions are as follows:

\begin{itemize}
    \item Massive OB stars in star-forming regions can induce significant atmospheric escape for nearby ($d \lesssim 10^4$~AU, integrated EUV flux of $\gtrsim 10^{28}$~photons cm$^{-2}$.) planets and moons via extreme ultra-violet (EUV) photoevaporation. This is analogous to the external photoevaporation of protoplanetary disc, often referred to as ``proplyds''.
    \vspace{0.2cm}

    \item For the exomoon candidates orbiting STORM 58 in the ONC, EUV photoevaporation from $\theta^1$ Ori C ($d\gtrsim 3860$~AU) competes with bolometric heating from the young planet itself, both of which can drive atmospheric escape. The EUV flux must establish an ionisation front interior to the bolometrically-driven wind sonic point in order to dictate the escape rates. 
    \vspace{0.2cm}

    \item For STORM 58, we find that moons with lower masses ($\lesssim 1-2M_\oplus$) on shorter orbital periods ($\lesssim 5$~days) are stripped of a H/He dominated atmosphere by a {\jr{Roche-limited outflow with heating dominated by bolometric radiation from the host planet.}} If an atmosphere survives this initial bolometric escape phase, then photoevaporation dominates for the remaining main-sequence lifetimes of $\theta^1$ Ori C1 and C2, lasting $\sim 20$~Myr. For intermediate mass planets, this EUV photoevaporation can also strip the atmosphere. We note that the precise threshold for a moon to be stripped is sensitive to the ratio of atmospheric opacities to incoming and outgoing radiation.
    \vspace{0.2cm}

    \item $\theta^1$ Ori C1 ($\approx 33M_\odot$) has a main sequence lifetime of $\sim 5$~Myr. If this ends with a core-collapse supernova, two mechanisms induce additional atmospheric escape for nearby atmosphere-hosting bodies. Bolometric heating and ram stripping from the supernova ejecta can induce significant, albeit short-lived escape rates. While this has a negligible impact on the total mass budget of an atmosphere, we speculate that it can have dramatic effects on atmospheric chemistry and weather.

    \item Our analysis is applicable for any low-mass atmosphere-hosting body in the proximity to OB stars. However, in the case of STORM 58, our predictions will improve with better constraints on its proper motion in the ONC, as well as the moons' radii, orbital periods, masses, and ages.
\end{itemize}

\vspace{1cm}

\section*{Acknowledgements}
We are grateful to the anonymous referee for valuable comments that helped improve this paper. JGR gratefully acknowledges support from the Kavli Foundation. This work is based on observations made with the NASA/ESA/CSA James Webb Space Telescope. The data presented in this paper were obtained from the Mikulski Archive for Space Telescopes (MAST) at the Space Telescope Science Institute. The specific GO~8155 observations analyzed can be accessed via \dataset[https://doi.org/10.17909/96w0-ds39]{https://doi.org/10.17909/96w0-ds39}. GTO~1256 JWST/NIRCam archival imaging of the ONC was used for supplemental photometry and can be accessed via \dataset[https://doi.org/10.17909/qb1v-fc62]{https://doi.org/10.17909/qb1v-fc62}.  STScI is operated by the Association of Universities for Research in Astronomy, Inc., under NASA contract NAS5–26555. Support to MAST for these data is provided by the NASA Office of Space Science via grant NAG5–7584 and by other grants and contracts. These observations are associated with program GO\,\#8155. Support for program GO\,\#8155 was provided by NASA through a grant from the Space Telescope Science Institute, which is operated by the Association of Universities for Research in Astronomy, Inc., under NASA contract NAS 5-03127.

\bibliography{references}{}
\bibliographystyle{aasjournal}

\appendix

\section{Supernova ejecta and ram-pressure stripping} \label{app:ram}
As discussed in Section \ref{sec:ramstripping}, the internal pressure of the supernova ejecta rapidly becomes negligible compared with their kinetic energy. This means we can model the expansion as homologous with $r = vt$. The velocity distribution is frequently modelled as  a broken power law \citep{Chevalier1982,Matzner1999},
\begin{equation}
\rho(v, t) = \rho_t(t)
\begin{cases}
\left( v / v_t \right)^{-\delta}, & v \leq v_t, \\[3pt]
\left( v / v_t \right)^{-n}, & v_t < v \leq v_{\max},
\end{cases}
\label{eq:ejecta_profile_app}
\end{equation}
where the velocity has a maximum value of $v_{\max} = 3 \times 10^4~\mathrm{km\,s^{-1}}$ and transitions from the two power law relations at $v_t$. Requiring Equation~\ref{eq:ejecta_profile_app} to reproduce the total mass and kinetic energy,
\begin{align}
M_{\mathrm{ej}} &= \int 4\pi r^2 \rho \, dr
= 4\pi t^3 \rho_t v_t^3 \left[ \tfrac{1}{3 - \delta} + \tfrac{1}{n - 3} \right],
\label{eq:Mej_app} \\
E_{\mathrm{SN}} &= \int \tfrac{1}{2} v^2 \, dm
= 2\pi t^3 \rho_t v_t^5 \left[ \tfrac{1}{5 - \delta} + \tfrac{1}{n - 5} \right],
\label{eq:Esn_app}
\end{align}
Dividing Equation~\ref{eq:Esn_app} by \ref{eq:Mej_app} eliminates $\rho_t$ and $t$,
\begin{equation}
v_t = \sqrt{\frac{2 E_{\mathrm{SN}}}{M_{\mathrm{ej}}}}
\left[ \frac{(3 - \delta)^{-1} + (n - 3)^{-1}}
{(5 - \delta)^{-1} + (n - 5)^{-1}} \right]^{1/2},
\label{eq:vt_app}
\end{equation}
giving the factor $1.20$ in Equation~\ref{eq:vt} for $\delta = 1$, $n = 10$. This means that the fast tail carries a disproportionate fraction of the energy. Rearranging Equation~\ref{eq:Mej_app} gives
\begin{equation}
\rho_t(t) = \frac{M_{\mathrm{ej}} \, (3 - \delta)(n - 3)}
{4\pi (n - \delta) \, (v_t t)^3}.
\label{eq:rhot_app}
\end{equation}
With $v = d/t$, the ram pressure $P_{\mathrm{ram}} = \rho v^2$ increases on the outer profile as $P_{\mathrm{ram}} \propto t^{\,n-5}$ and decreases on the inner profile as $t^{\,\delta - 5} = t^{-4}$, peaking at $t_{\mathrm{peak}} = d/v_t$ where
\begin{equation}
P_{\mathrm{ram}}^{\mathrm{peak}}
= \frac{M_{\mathrm{ej}} \, (3 - \delta)(n - 3)}{4\pi (n - \delta) \, d^3} \, v_t^2 .
\label{eq:Pram_peak_app}
\end{equation}
We define the stripping radius as the radial position at which the ram pressure matches the local gas pressure. This is located from $P_{\mathrm{ram}} = \rho(r) c_\text{eq}^2$ with the hydrostatic profile (Equation~\ref{eq:density_profile_isotherm}),
\begin{equation} \label{eq:Rstrip_app}
\frac{1}{R_{\mathrm{strip}}} = \frac{1}{R_{\mathrm{IF}}}
+ \frac{1}{2 R_{\mathrm{B}}} \ln \frac{P_{\mathrm{ram}}}{P_{\mathrm{w}}}, 
\end{equation}
with $P_{\mathrm{w}}$ the wind pressure at the ionisation front. The mass above $R_{\mathrm{strip}}$ is dominated within one scale height, $H = R_{\mathrm{strip}}^2/2R_{\mathrm{B}}$), with $M_{\mathrm{shell}} \approx 2\pi R_{\mathrm{strip}}^4 \rho(R_{\mathrm{strip}}) / R_{\mathrm{B}}$ being removed on the sound-crossing time $\tau_{\mathrm{dyn}} = R_{\mathrm{strip}}/ c_\text{s,eq}$ subject to a momentum-limit:
\begin{equation}
\dot{M}_{\mathrm{ram}} = \min\!\left(
\frac{M_{\mathrm{shell}}}{\tau_{\mathrm{dyn}}}, \;
\frac{\pi R_{\mathrm{strip}}^2 \, P_{\mathrm{ram}}}{v_{\mathrm{esc}}(R_{\mathrm{strip}})}
\right).
\label{eq:Mdot_ram_app}
\end{equation}
Here, the first term represents the rate at which the underlying atmosphere can refill the stripped mass shell on the sound-crossing time. The second term enforces momentum conservation. Bound gas cannot be stripped faster than the ejecta deliver the momentum needed to unbind it, i.e. the intercepted momentum flux $\pi R_{\mathrm{strip}}^2 P_{\mathrm{ram}}$ divided by the escape speed $v_{\mathrm{esc}}(R_{\mathrm{strip}})$. The physical process by which material is removed is via Kelvin-Helmholtz shear instabilities. These remove the exposed shell on a growth time $\tau_{\mathrm{KH}} \sim \chi^{1/2}\lambda/v \sim$ days (for density contrast $\chi \sim 10^6$ and instability wavelength $\lambda \sim R_{\mathrm{strip}}$), which is far shorter than exposure time to the ejecta (years to decades). However, buoyancy stabilises modes longer than $\lambda_{\max} \sim 2\pi v^2 \rho_{\mathrm{ej}} / (g\,\rho_{\mathrm{atm}})$, which reduces rapidly as one moves deeper into the atmosphere (since $\rho_{\mathrm{atm}}$ rises exponentially). Hence, stripping becomes inefficient within a scale height deeper from $R_{\mathrm{strip}}$.



\end{document}